\documentclass[aps,prd,twocolumn,showpacs,superscriptaddress,preprintnumbers,floatfix,amsmath,amssymb,eufrak,table]{revtex4-1}
\pdfoutput=1
\usepackage{graphicx}
\usepackage{dcolumn}
\usepackage{bm}
\usepackage{slashed}
\usepackage{amsmath,graphicx}
\usepackage[colorlinks=true,linktocpage=true,linkcolor=blue,citecolor=blue]{hyperref}
\usepackage{float}
\usepackage{nicefrac}
\usepackage{amsmath}
\usepackage{subfigure} 
\usepackage{bbold} 
\usepackage[makeroom]{cancel}
\usepackage{stmaryrd} 

\usepackage{ulem}
\usepackage{color}
\usepackage{hyperref}   
\usepackage{appendix}
\usepackage{epsfig}
\usepackage{epstopdf}
\usepackage{comment}
\usepackage[dvipsnames]{xcolor}
\begin{document}


\title{Chiral anomaly-induced magneto-thermoelectric transport in relativistic plasma}

\author{ Anandhakrishnan S R}
\email{25dr0088@iitism.ac.in}
\affiliation{Department of Physics, Indian Institute of Technology (Indian School of Mines) Dhanbad, Jharkhand 826004, India}

\author{Gowthama K K}
\email{k$_$gowthama@iitb.ac.in}
\affiliation{Indian Institute of Technology Bombay, Mumbai 400076, India}

\author{Manu Kurian}
\email{manukurian@iitism.ac.in}
\affiliation{Department of Physics, Indian Institute of Technology (Indian School of Mines) Dhanbad, Jharkhand 826004, India}

\author{Sadhana Dash}
\email{sadhana@phy.iitb.ac.in}
\affiliation{Indian Institute of Technology Bombay, Mumbai 400076, India}

\begin{abstract}

We investigate transverse magneto-thermoelectric transport in a relativistic chiral QCD plasma within the framework of Berry curvature-modified kinetic theory. To account for collisional effects, we incorporate an appropriate collision kernel into the Boltzmann equation and examine the resulting chiral anomaly-induced thermoelectric responses. The linear-order thermoelectric transport properties of the magnetized plasma are quantified in terms of the Seebeck and Nernst coefficients. We specifically investigate the anomalous contributions to these coefficients arising from the imbalance between right- and left-handed chiral fermions. These contributions originate from the Berry curvature-induced anomalous Hall and magnetization currents, which modify the thermoelectric response of the chiral medium. Furthermore, we explore the influence of chiral imbalance on higher-order thermoelectric transport through the Thomson effects. Our results highlight the significant role of chiral asymmetry in modifying magneto-thermoelectric transport, demonstrating how the interplay between chiral asymmetry and the magnetic field gives rise to anomalous thermoelectric responses that are absent in a parity-symmetric equilibrium state.
\end{abstract}

\maketitle




\section{Introduction} \label{introduction}
Parity-violating effects have attracted a significant amount of interest in a wide range of physics. One of the prominent examples is the realization of anomalous transport processes in chiral imbalance plasma~\cite{Kharzeev:2007jp,Kharzeev:2013ffa,Hidaka:2017auj,Shovkovy:2021yyw, Sadofyev:2010is}. The chiral asymmetry is characterized by the chiral chemical potential $\mu_5$ that quantifies the difference between the number of left-handed and right-handed fermions in the system. When chiral asymmetry coexists with a magnetic field, it gives rise to a remarkable quantum phenomenon known as the Chiral Magnetic Effect (CME)~\cite{Fukushima:2008xe}-the generation of an electric current along the direction of the magnetic field due to the chiral imbalance. The conditions required for the CME, namely, a chiral imbalance and a strong magnetic field, can be realized in the quark-gluon plasma (QGP) created during heavy-ion collisions at the Relativistic Heavy Ion Collider (RHIC) and the Large Hadron Collider (LHC), see the recent reviews~\cite{Kharzeev:2024zzm, Hattori:2016emy} for a detailed discussion. Recent studies indicate that extremely strong magnetic fields are generated in non-central collisions~\cite{ALICE:2019sgg,Deng:2012pc}. Furthermore, QCD allows topological transitions that give rise to chiral anomaly in the QGP. These factors make the QGP a promising platform for the exploration of chiral transport phenomena~\cite{Shi:2019wzi, Kharzeev:2015znc}. Other examples of relativistic chiral plasma include the electroweak plasma of the early Universe~\cite{Joyce:1997uy} and electromagnetic plasmas in extreme astrophysical environments such as neutron stars~\cite{Ohnishi:2014uea,Charbonneau:2009ax}.

The inclusion of chiral asymmetry in relativistic matter drastically affects its transport phenomena. The study of chiral transport can give us crucial details about the anomalous breaking of chiral symmetry in a medium. It also provides an opportunity to study the topological structure of QCD. The chiral anomaly in the presence of an external magnetic field can give rise to several intriguing magneto-transport phenomena. While electric charge and momentum transport within chiral plasma has been extensively investigated~\cite{Chen:2016xtg,She:2017icp,Son:2009tf,Hattori:2017usa, Jamal:2026rjk, Ghosh:2023ghi, Satow:2014lva, Gorbar:2016qfh, Dayi:2017xrr, Gorbar:2016sey}, its thermal and thermoelectric counterparts in relativistic, chiral-asymmetric media have received comparatively little attention. In the present study, we explore the thermoelectric effect in the presence of an external magnetic field in a relativistic chiral plasma. The presence of the magnetic field introduces a preferred direction in space by breaking the isotropy of the medium and induces anisotropy in the thermodynamic and transport properties of the medium~\cite{Karmakar:2019tdp, Kurian:2017yxj, K:2021sct, Hattori:2022hyo, Kurian:2018qwb, Goswami:2023eol, Das:2019pqd, Sarkar:2026dtg, Das:2019ppb, Panday:2022sxb, Panday:2021itx}. This anisotropy not only modifies the conventional Seebeck effect, which describes the generation of an electric current in response to a temperature gradient, but also gives rise to the Nernst effect, wherein a transverse electric current is generated perpendicular to both the external magnetic field and the temperature gradient in the medium~\cite{Das:2020beh, Kurian:2021zyb, Khan:2023kkg, Zhang:2024htn, Singh:2025rwc, Dey:2020sbm, Shaikh:2024tjn, Singh:2025geq, K:2022pzc, Wani:2026yeo, Khan:2022apd, Gabuzyan:2025ben, Rath:2025zhw}. Moreover, the chiral anomaly can give rise to anomalous thermoelectric responses, including the chiral anomaly-induced Nernst effect, observed in systems such as Weyl semimetals~\cite{Nandy_2021}. The interplay between chiral asymmetry and the magnetic field can significantly modify the thermoelectric transport in a chiral plasma, making the exploration of magneto-thermoelectric transport in relativistic chiral plasma an interesting task, and this sets the motivation of the current analysis.  

The transport phenomena associated with chiral media inherently involve non-equilibrium conditions. Kinetic theory is a natural framework to study non-equilibrium dynamics. Chiral anomaly can be incorporated in the relativistic Boltzmann equation via Berry curvature corrections, which provide the evolution of chiral plasma~\cite{Stephanov:2012ki, Son:2012wh, Hidaka:2016yjf}. We show that the Berry curvature correction significantly alters the chiral thermoelectric transport. In the current study, we present the calculation of chiral-anomaly induced Seebeck and Nernst coefficients in a magnetized relativistic plasma. We have also explored the higher-order thermoelectric effects-the magneto-Thomson effect and the transverse Thomson effect in the chiral medium. 

We organize the manuscript as follows. Section~\ref{SectionII} is devoted to the mathematical formulation of magneto-thermoelectric transport in a relativistic collisional plasma with chiral imbalance. Results and the following discussions are presented in section~\ref{SectionIII}, and we summarize the analysis in section~\ref{SectionIV} with an outlook.

\section{Chiral magneto-thermoelectric transport }\label{SectionII}

\subsection{Berry curvature-modified kinetic theory}
We consider a relativistic system at finite temperature and chemical potential, taking into account both particles and anti-particles. Specifically, we consider a single species of right-handed Weyl fermion field whose quantization gives us right-handed fermionic particles with helicity $h = +1/2$ and left-handed antiparticles with $h = - 1/2$. They carry $U(1)$ charge of $q_{+} = +q$ and $q_{-}=-q$, respectively, and couples to external gauge potential $A_{\mu}$. The chiral imbalance between the right-handed and left-handed fermions can be parameterized in terms of the chiral chemical potential, $\mu_5\equiv \mu_R-\mu_L$. The spacetime evolution of the distribution function $f_\lambda ({\bf p}, {\bf x}, t)$, where $\lambda=+$ for right-handed and $\lambda=-$ for left-handed fermions, with momentum ${\bf p}$ at spacetime point $({\bf x}, t)$ can be described by the Boltzmann equation as~\cite{Stephanov:2012ki, Chen:2016xtg},
\begin{align}
   \frac{\partial f_\lambda}{\partial t}+\dot{\bf x}_\lambda \cdot \frac{\partial f_\lambda}{\partial {\bf x}}+\dot{\bf p}_\lambda \cdot \frac{\partial f_\lambda}{\partial {\bf p}}=I_{coll},
   \label{0}
\end{align}
where ${\bf x}_\lambda$ and ${\bf p}_\lambda$ can be obtained from the equation of motion of the chiral fermion, and $I_{coll}$ denotes the collision term. For a chiral medium, the equations of motion are defined as,
\begin{align}
   &\sqrt{G}\,\dot{\bf x}_\lambda= \frac{\partial \epsilon}{\partial {\bf p}}+ q_{\lambda}{\bf E}\times{\bf \Omega} + q_{\lambda} {\bf B} \bigg(\frac{\partial \epsilon}{\partial {\bf p}}\cdot{\bf \Omega}\bigg),\label{1}\\
   &\sqrt{G}\,\dot{\bf p}_\lambda= q_{\lambda} {\bf E}+ q_{\lambda} \frac{\partial \epsilon}{\partial {\bf p}}\times {\bf B}+ q_{\lambda}^2 ({\bf E}\cdot{\bf B}){\bf \Omega}.\label{2} 
\end{align}
Here, $\textbf{E}$ and $\textbf{B}$ are the external electric and magnetic fields and ${\bf \Omega}$ is the Berry curvature given by, ${\bf \Omega} = \nabla_{p} \times \textbf{A}_p
= \lambda \frac{\hat{\textbf{p}}}{2|\textbf{p}|^2}$, with $A_p$ being the  Berry connection in momentum space that arises from the chirality (helicity) projection of the particle or antiparticle wave functions. Note that particles and antiparticles have opposite signs of Berry connection, reflecting their opposite chiralities. The Phase-space factor $G$ is related to the Berry curvature as, $G = 1+q_{\lambda} {\bf \Omega \cdot\textbf{B}}$. The equations of motion for $\textbf{x}$ and $\textbf{p}$ are modified by the Berry curvature contributions. In the limit ${\bf \Omega} = 0$, that is,  in the absence of chirality in the system, $G \to 1$ and Eq.~(\ref{1}) and Eq.~(\ref{2}) reduce to the conventional equations and hence the Boltzmann equation reverts back to its standard relativistic form. 

The presence of Berry curvature modifies the single particle energy dispersion through the coupling of the particle's magnetic moment to the external magnetic field. The resulting energy dispersion, incorporating the correction required for Lorentz invariance at the semiclassical level, is given by~\cite{Satow:2014lva}
\begin{equation}\label{ED}
    \epsilon = |\textbf{p}| - q_\lambda\frac{\textbf{B}.\hat{\textbf{p}}}{2|\textbf{p}|}.
\end{equation}
 The second term can be interpreted as an interaction between spin-induced magnetic moment and the magnetic field.  Its sign is controlled by the combined helicity and charge of the particle. Although particles and antiparticles possess opposite helicities and opposite charges, the product of these two quantities remains invariant under particle–antiparticle interchange. 

\subsection{Chiral anomaly-induced thermoelectric transport}
The thermoelectric response of a medium arises from the electric field induced by a temperature gradient. In the presence of a magnetic field, the transport response acquires an additional component due to the Lorentz force acting on the particle. Further, the introduction of chirality in the system leads to new phenomena as particles with different chirality behave differently under a magnetic field, and their imbalance can lead to new currents. In this section, we examine the impact of chirality on the thermoelectric response of the system. The electric current generated can be written as~\cite{Son:2012zy}, 
\begin{align}\label{J}
{\bf J} =& \sum_{\lambda}q_{\lambda}\int \frac{d^3 p}{(2\pi)^3}
\Bigg[
\textbf{V}\delta f_{\lambda}
+q_{\lambda}\left(\textbf{E}\times{\bf \Omega}\right) f_{\lambda}^0
\nonumber\\
&-\epsilon{\bf \Omega}\times
\left(\frac{\partial f_{\lambda}^0}{\partial \textbf{x}}\right)
-q_{\lambda}
\left({\bf \Omega}\cdot
\frac{\partial f_{\lambda}^0}{\partial \textbf{p}}\right)
\epsilon{\bf B}
\Bigg],
\end{align}
where $\textbf{V}$ is the particle velocity, $f_{\lambda}^0$ is the equilibrium distribution, and $\delta f_{\lambda}$ is the non-equilibrium correction to the distribution function, $f_{\lambda} = f_{\lambda}^0 +\delta f_{\lambda}$. 
The first term in Eq.~(\ref{J}) represents the conventional convective current, which arises from the non-equilibrium correction to the distribution function. The second term corresponds to the anomalous Hall current, originating from the Berry curvature-induced anomalous velocity in the presence of an external electric field. The third term corresponds to the magnetization current~\cite{Chen:2014cla}, which originates from the intrinsic magnetic moment of chiral fermions, and the last term contributes to the CME current. By employing the Relaxation Time Approximation (RTA) in the chiral medium~\cite{Anderson:1974nyl, Gorbar:2016qfh}, the Boltzmann equation can be expressed as,
\begin{align}
   \frac{\partial f_\lambda}{\partial t}+\dot{\bf x}_\lambda \cdot \frac{\partial f_\lambda}{\partial {\bf x}}+\dot{\bf p}_\lambda \cdot \frac{\partial f_\lambda}{\partial {\bf p}}=-\frac{\delta f_{\lambda}}{\tau_R},  
\end{align}
where $\tau_R$ is the thermal relaxation time. We employ the Fermi-Dirac distribution function with chiral potential as the equilibrium distribution function~\cite{Manuel:2014dza}:
\begin{align}
    &f_{+}^0 = \frac{1}{\exp{[\frac{1}{T}(|\textbf{p}|-q_\lambda\textbf{B}.\hat{\textbf{p}}/2|\textbf{p}|-\mu_R)]}+1},\\
    &\bar{f}_{-}^0 = \frac{1}{\exp{[\frac{1}{T}(|\textbf{p}|-q_\lambda \textbf{B}.\hat{\textbf{p}}/2|\textbf{p}|+\mu_L)]}+1}.
\end{align}
We use the following ansatz to obtain non-equilibrium corrections to the distribution function. The quantity $\delta f_{\lambda}$ is expanded in terms of the external fields as, 
\begin{align}
    \delta f_{\lambda}  \label{feq}
    =& \Big[\Big(\alpha_1 \textbf{E}+\alpha_2 \pmb{\nabla}T+\alpha_3\textbf{B}+\alpha_4 (\textbf{B} \times \pmb{\nabla}T) \nonumber\\&+\alpha_5 (\textbf{B}\times \textbf{E})\Big)\cdot\textbf{p}\Big]\frac{\partial f_{\lambda}^0 }{\partial \epsilon}.
\end{align}
In the present analysis, we consider linear response effects. In addition to the conventional responses driven by electric fields and thermal gradients separately, the simultaneous presence of both can give rise to an additional non-linear response~\cite{Chen:2016xtg}. The unknown quantities $\alpha_i$ ($i=1,2,3,4,5$) can be obtained by substituting Eq.~(\ref{feq}) into the Boltzmann equation. We obtain,
\begin{align}\label{main}
&-\frac{\left(\epsilon-\mu_\lambda\right)}{T}
\left(\textbf{V}.{\pmb\nabla}T\right)
-\left(\textbf{B}.{\pmb\nabla}T\right)
\frac{\left(\epsilon-\mu_\lambda\right)}{T}
\left({\pmb\Omega}.\textbf{V}\right)
+q_\lambda\left(\textbf{E}.\textbf{V}\right)
\nonumber\\[7pt]
&+\left(\textbf{B}.\textbf{E}\right)
\left({\pmb\Omega}.\textbf{V}\right)
+\alpha_1q_\lambda
\left[(\textbf{V}\times\textbf{B}).\textbf{E}\right]
+\alpha_2q_\lambda
\left[(\textbf{V}\times\textbf{B}).{\pmb\nabla}T\right]
\nonumber\\[8pt]
&+\alpha_3q_\lambda
\left[(\textbf{V}\times\textbf{B}).\textbf{B}\right]
+\alpha_4q_\lambda
\left[(\textbf{V}\times\textbf{B}).
(\textbf{B}\times{\pmb\nabla}T)\right]
\nonumber\\[7pt]
&+\alpha_5q_\lambda
\left[(\textbf{V}\times\textbf{B}).
(\textbf{B}\times\textbf{E})\right]
=-\frac{\sqrt{G}\,\epsilon}{\tau_R}\Bigg[
\alpha_1(\textbf{V}.\textbf{E})
+\alpha_2({\pmb\nabla}T.\textbf{V})
\nonumber\\
&+\alpha_3(\textbf{B}.\textbf{V})
+\alpha_4[(\textbf{B}\times{\pmb\nabla}T).\textbf{V}]
+\alpha_5[(\textbf{B}\times\textbf{E}).\textbf{V}]
\Bigg].
\end{align}
where $\mu_{\lambda=1}\equiv\mu_R$ and $\mu_{\lambda=-1}\equiv\mu_L$. In the present calculation, we consider an external magnetic field 
oriented along the $z$-direction, $\mathbf{B}=B\hat{\mathbf{z}}$, 
while the temperature gradient and electric field are restricted to the transverse 
$x$-$y$ plane.
By matching the tensor structures on both sides of Eq.~(\ref{main}), we obtain a set of coupled equations as,
\begin{align}
-\sqrt{G}\,\frac{\epsilon}{\tau_R}\, \alpha_1 &= q_\lambda \left[ 1 - \alpha_5 |\textbf{B}|^2 \right], \\
-\sqrt{G}\,\frac{\epsilon}{\tau_R}\, \alpha_2 &= \left[ -\frac{(\epsilon - \mu_\lambda)}{T} - \alpha_4\, q_\lambda\, |\textbf{B}|^2 \right], \\
\alpha_3 &= 0, \\
-\sqrt{G}\,\frac{\epsilon}{\tau_R}\, \alpha_4 &= \alpha_2\, q_\lambda, \\
-\sqrt{G}\,\frac{\epsilon}{\tau_R}\, \alpha_5 &= \alpha_1\, q_\lambda.
\end{align}
Solving these equations, we obtain a set of algebraic relations that can be used to determine the coefficients $\alpha_i$. The resulting expressions for $\alpha_i$ are given by
\begin{align}
    &\alpha_1 = -\frac{\tau_R G \epsilon q_{\lambda} }{G^2 \epsilon^2 +\tau_R^2 |\textbf{B}|^2 q_{\lambda}^2},\\
    &\alpha_2 = \frac{\tau_R G \epsilon (\frac{\epsilon-\mu_\lambda}{T})}{G^2 \epsilon^2 +\tau_R^2 |\textbf{B}|^2 q_{\lambda}^2}, \\
    &\alpha_3 = 0,\\
    &\alpha_4 = -\frac{\tau_R^2 q_{\lambda} (\frac{\epsilon-\mu_\lambda}{T})}{G^2 \epsilon^2 +\tau_R^2 |\textbf{B}|^2 q_{\lambda}^2}, \\
    &\alpha_5 = \frac{\tau_R^2 q_{\lambda}^2 }{G^2 \epsilon^2 +\tau_R^2 |\textbf{B}|^2 q_{\lambda}^2}.
\end{align}
By employing Eq.~(\ref{feq}) in Eq.~(\ref{J}), we can write the components of the current as, 
\begin{align}
    J_x =&  \tau_R \sum_{\lambda}\int \frac{d^3p |\textbf{V}|^2}{3(2\pi)^3(G^2 + \tau_R^2 \omega_{\lambda}^2)}\Bigg[-Gq_{\lambda}^2 E_x -q_{\lambda}^2 \tau_R E_y \omega_{\lambda} \nonumber\\ &+q_{\lambda} \frac{\epsilon -\mu_\lambda}{T} G \frac{dT}{dx}+ q_{\lambda} \frac{\epsilon -\mu_\lambda}{T} \tau_R \omega_{\lambda} \frac{dT}{dy} \Bigg]\frac{\partial f_{\lambda}^0}{\partial \epsilon}\nonumber\\ &+ \sum_{\lambda}\int 
    \frac{d^3 p}{(2\pi)^3} \Bigg[q_{\lambda}^2 E_y \Omega f_{\lambda}^0 -q_{\lambda} \epsilon \Omega \frac{\epsilon -\mu_\lambda}{T}\frac{dT}{dy}\frac{\partial f_{\lambda}^0}{\partial \epsilon}  \Bigg],\\
    J_y =&  \tau_R \sum_{\lambda}\int \frac{d^3p |\textbf{V}|^2}{3(2\pi)^3(G^2 + \tau_R^2 \omega_{\lambda}^2)}\Bigg[-Gq_{\lambda}^2 E_y +q_{\lambda}^2 \tau_R E_x \omega_{\lambda}\nonumber\\ & +q_{\lambda} \frac{\epsilon -\mu_\lambda}{T} G \frac{dT}{dy}- q_{\lambda} \frac{\epsilon -\mu_\lambda}{T} \tau_R \omega_{\lambda} \frac{dT}{dx} \Bigg]\frac{\partial f_{\lambda}^0}{\partial \epsilon}\nonumber\\ &- \sum_{\lambda}\int 
    \frac{d^3 p}{(2\pi)^3} \Bigg[q_{\lambda}^2 E_x \Omega f_{\lambda}^0 -q_{\lambda} \epsilon \Omega\frac{\epsilon -\mu_\lambda}{T}\frac{dT}{dx}\frac{\partial f_{\lambda}^0}{\partial \epsilon}  \Bigg],
\end{align}
where $\omega_{\lambda} = q_{\lambda}B/\epsilon$. To characterize the thermoelectric response, we consider the steady-state condition, under which the net electric current vanishes $\mathbf{J}=0$. In this limit, the electric field generated in response to an applied temperature gradient can be determined from the transport equation. In the presence of an external magnetic field, the thermoelectric response becomes anisotropic, allowing the induced electric field to develop components along distinct spatial directions. In particular, these components can be decomposed into one parallel to the temperature gradient $\boldsymbol{\nabla}T$, and another perpendicular to both the temperature gradient and the magnetic field, along $\boldsymbol{\nabla}T\times\mathbf{B}$. The first contribution is associated with the Seebeck effect, while the transverse response corresponds to the Nernst effect. We characterize these two contributions through the magnetic field-dependent Seebeck coefficient $S_B$, and Nernst coefficient $N|{\bf B}|$ (Nernst coefficient multiplied by the magnitude of the magnetic field), respectively. Accordingly, the induced electric field can be expressed in terms of these two independent thermoelectric responses as, 
\begin{align}
    &E_x =S_B \frac{dT}{dx} +N|{\bf B}| \frac{dT}{dy}, \\
    &E_y =S_B \frac{dT}{dy} -N|{\bf B}| \frac{dT}{dx}.
\end{align}
For a chiral plasma subjected to an external magnetic field, the Seebeck and Nernst coefficients can be expressed as,
\begin{align}
    &S_B =\frac{M_1 M_3 +(M_2 -L_3)(M_4-L_4)}{M_1^2 +(M_2 -L_3)^2},\label{SB} \\
    &N|{\bf B}| =\frac{M_1 (M_4 -L_4) -M_3(M_2-L_3)}{M_1^2 +(M_2 -L_3)^2}.\label{NB}
\end{align}
Here, $M_i$, $L_i$ are thermodynamic integrals which can be defined as,
\begin{align}\label{18}
    &M_1 = \frac{1}{3}\sum_{\lambda}\int \frac{d^3 p}{(2\pi)^3}\frac{\tau_R |\textbf{V}|^2 Gq_{\lambda}^2}{\left(G^2 +\tau_R^2\omega_{\lambda}^2\right)}\frac{\partial f_{\lambda}^0}{\partial \epsilon},\\
    &M_2 = \frac{1}{3}\sum_{\lambda}\int \frac{d^3 p}{(2\pi)^3} \frac{\tau_R^2 |\textbf{V}|^2 \omega_{\lambda} q_{\lambda}^2}{\left(G^2 +\tau_R^2\omega_{\lambda}^2\right)}\frac{\partial f_{\lambda}^0}{\partial \epsilon},\\
    &M_3 = \frac{1}{3}\sum_{\lambda}\int \frac{d^3 p}{(2\pi)^3} \frac{\tau_R |\textbf{V}|^2 G q_{\lambda}}{\left(G^2 +\tau_R^2\omega_{\lambda}^2\right)}\left(\frac{\epsilon -\mu_\lambda}{T}\right)\frac{\partial f_{\lambda}^0}{\partial \epsilon},\\
    &M_4 = \frac{1}{3}\sum_{\lambda}\int \frac{d^3 p}{(2\pi)^3}\frac{\tau_R^2 |\textbf{V}|^2 \omega_{\lambda} q_{\lambda}}{\left(G^2 +\tau_R^2\omega_{\lambda}^2\right)}\left(\frac{\epsilon -\mu_\lambda}{T}\right)\frac{\partial f_{\lambda}^0}{\partial \epsilon},\label{21}\\
    &L_3 = \frac{1}{3}\sum_{\lambda}\int \frac{d^3 p}{(2\pi)^3}q_{\lambda}^2 \Omega f_{\lambda}^0,\\
    &L_4 = \frac{1}{3}\sum_{\lambda}\int \frac{d^3 p}{(2\pi)^3} q_{\lambda} \epsilon \left(\frac{\epsilon -\mu_\lambda}{T}\right)\Omega \frac{\partial f_{\lambda}^0}{\partial \epsilon}.
\end{align}
\begin{figure*}
    \centering
    \centering
    \includegraphics[width=0.485\textwidth]{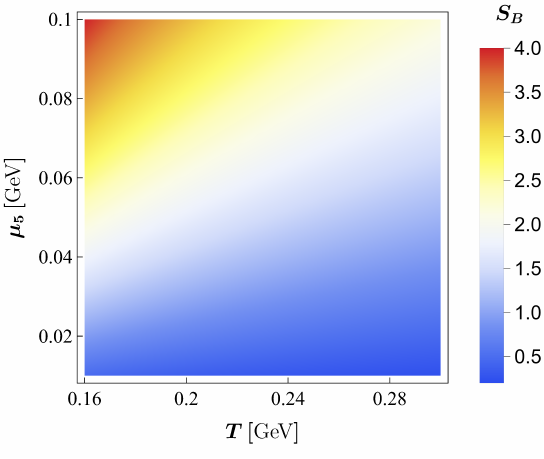}
    \includegraphics[width=0.485\textwidth]{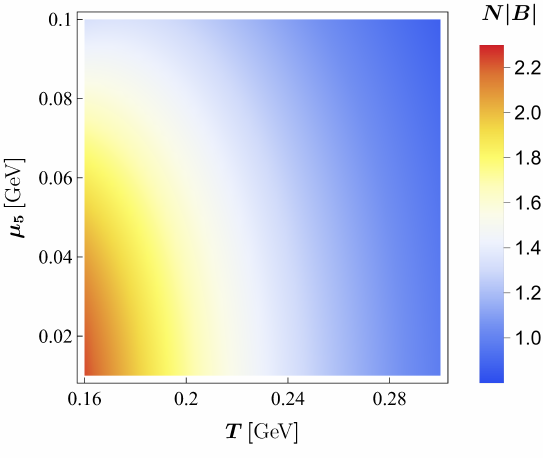}
    \caption{\small Seebeck (left panel) and Nernst (right panel) coefficients as functions of temperature and chiral chemical potential. }
\label{f3}
\end{figure*}
The Berry curvature contributions enter the thermoelectric response through two distinct mechanisms. First, the Berry curvature modification of the semiclassical phase-space dynamics is incorporated through the factor $G$, which appears in the solution of the Boltzmann equation. This modifies the non-equilibrium distribution function and consequently changes the transport integrals $M_{i}$. Second, the electric current expression contains explicit Berry curvature-dependent contributions arising from the anomalous velocity terms. The term proportional to $\mathbf{E}\times\boldsymbol{\Omega}$ generates a transverse current in response to the electric field, providing an anomalous Hall-type contribution. Similarly, the term involving $\boldsymbol{\Omega}\times\frac{\partial f^0_\lambda}{\partial \textbf{x}}$ produces an additional transverse current directly driven by the temperature gradient. These two contributions give rise to the integrals $L_3$ and $L_4$, respectively. Consequently, the resulting Seebeck and Nernst coefficients incorporate both the conventional magnetic field-induced transport and the additional \textit{anomalous contributions} associated with the Berry curvature of chiral particles.

It is worth noting that these two mechanisms have different physical origins. The external magnetic field generates transverse transport through the Lorentz force, while Berry curvature modifies the particle dynamics through the geometric properties of their momentum-space wave functions. Although both mechanisms generate transverse contributions to the current, their interplay provides an additional channel for thermoelectric transport in a chiral medium.

The Seebeck and Nernst coefficients describe the linear thermoelectric
response of a medium to an applied temperature gradient. Their
temperature dependence gives rise to additional thermoelectric
phenomena, known as the magneto-Thomson and transverse Thomson effects,
which characterize the associated reversible heat absorption or
release. To investigate these responses, we consider the coupled
electrical and thermal transport of the medium. In the presence of
an external magnetic field along the $z$-direction, the transverse transport components (in the $x-y$ plane) become coupled. The corresponding
response relations can be expressed as~\cite{takahagi2025observation},
\begin{equation}
\begin{pmatrix}
E_x \\
E_y \\
I_x \\
I_y
\end{pmatrix}
=
\begin{pmatrix}
\rho_{xx} & \rho_{xy} & S_B & N|{\bf B}|\\
-\rho_{xy} & \rho_{xx} & -N|{\bf B}|& S_B \\
TS_B & TN|{\bf B}|& -\kappa'_{xx} & -\kappa'_{xy} \\
-TN|{\bf B}|& TS_B & \kappa'_{xy} & -\kappa'_{xx}
\end{pmatrix}
\begin{pmatrix}
J_x \\
J_y \\
\nabla_x T \\
\nabla_y T
\end{pmatrix}.
\label{28}
\end{equation}
Here, $J_{x,y}$ and $I_{x,y}$ denote the electrical and heat current
densities, respectively. The transport coefficients
include the electrical resistivity $\rho_{xx}$, Seebeck coefficient
$S_B$, thermal conductivity $\kappa'_{xx}$, Hall resistivity
$\rho_{xy}$, Nernst coefficient  $N|{\bf B}|$, and the transverse thermal conductivity
$\kappa'_{xy}$. In a chiral medium, Berry curvature corrections and chiral imbalance
modify the thermoelectric transport coefficients. Nevertheless,
for the transverse geometry considered here, the overall tensorial
structure of Eq.~(\ref{28}) is retained, with the corresponding
coefficients incorporating the chiral contributions. Although
the chiral magnetic effect generates an additional electric current
along the magnetic field direction, it does not directly contribute
to the transverse $x-y$ current components considered in the
present analysis. Thus, the same transport framework can be employed
to examine the magneto-Thomson and transverse Thomson effects in
the presence of chiral imbalance.

For an electric current density $J_x$ and a temperature gradient
along the $x$-direction, with the magnetic field oriented along
the $z$-direction, the heat production rate per unit volume can be defined as~\cite{takahagi2025observation,Singh:2025oja},
\begin{equation}
\begin{aligned}
\dot{Q} &= E_x J_x
-\frac{\partial I_x}{\partial x}, \\
&= \rho_{xx}J_x^2
+\frac{\partial}{\partial x}
\left(\kappa'_{xx}\frac{\partial T}{\partial x}\right)
-T\frac{\partial S_B}{\partial T}
J_x\frac{\partial T}{\partial x}.
\end{aligned}
\label{29}
\end{equation}
The last term represents the magneto-Thomson contribution.
Accordingly, the magneto-Thomson coefficient is defined as,
\begin{equation}
Th_B=T\frac{\partial S_B}{\partial T}.
\label{30}
\end{equation}
Similarly, when the electric current density, temperature
gradient, and magnetic field are oriented along the $x$,
$y$, and $z$-directions, respectively, the heat-production
rate per unit volume becomes
~\cite{takahagi2025observation,Singh:2025oja},
\begin{equation}
\begin{aligned}
\dot{Q} &= E_x J_x
-\frac{\partial I_y}{\partial y}, \\
&= \rho_{xx}J_x^2
+\frac{\partial}{\partial y}
\left(\kappa'_{xx}\frac{\partial T}{\partial y}\right)\\
&\quad+
\left(T\frac{\partial N|{\bf B}|}{\partial T}
+2N|{\bf B}|\right)
J_x\frac{\partial T}{\partial y}.
\end{aligned}
\label{31}
\end{equation}
The transverse Thomson coefficient is therefore given by
\begin{equation}
Th_N=T\frac{\partial N|{\bf B}|}{\partial T}+2N|{\bf B}|.
\label{32}
\end{equation}
The magneto-Thomson and transverse Thomson coefficients are
determined by the temperature dependence of the corresponding
linear thermoelectric coefficients, $S_B$ and $N|{\bf B}|$,
respectively. Consequently, the chiral imbalance and
Berry curvature corrections incorporated into the Seebeck
and Nernst coefficients are also reflected in these
higher-order thermoelectric responses.
\begin{figure*}[!t]
    \centering
    \centering
    \includegraphics[width=0.47\textwidth]{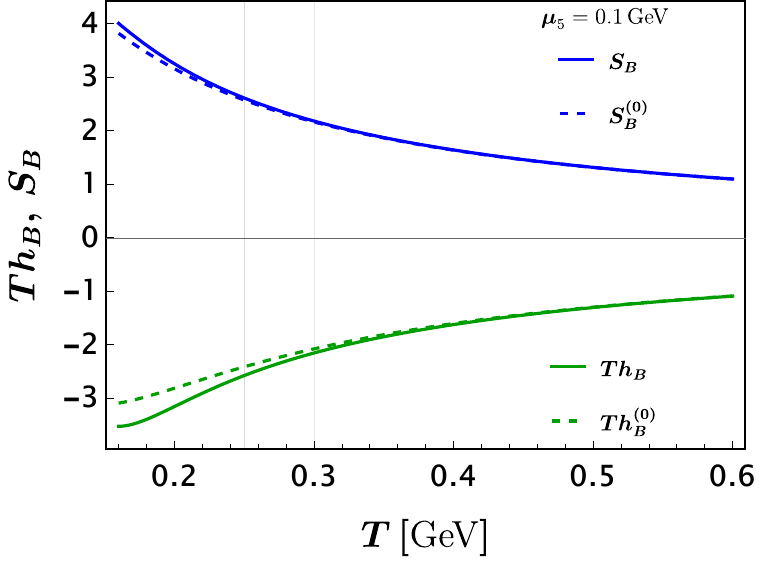}
    \hspace{0.02\textwidth}%
    \includegraphics[width=0.47\textwidth]{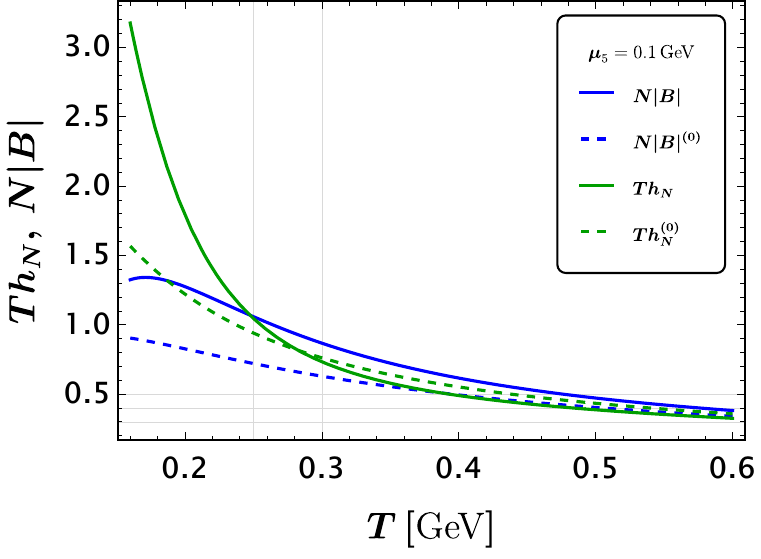}
    \caption{\small Temperature dependence of the Seebeck coefficients and the corresponding magneto-Thomson coefficients (left panel), and the Nernst coefficients and the corresponding transverse Thomson coefficients (right panel), at a fixed chiral chemical potential of $\mu_5=0.1$ GeV. Solid and dashed curves represent the results with and without the Berry curvature-induced anomalous contributions, respectively.}
\label{f4}
\end{figure*}
\section{Results and Discussions}\label{SectionIII}
The numerical results presented in this section correspond to a single fermion species, comprising right-handed particles and left-handed antiparticles, with charge magnitude $q=e$. 
We begin by discussing the Seebeck coefficient in the chiral medium. The Seebeck and Nernst coefficients in the medium are labeled as $S_B$ and $N|{\bf B}|$, and are as given in Eq.~(\ref{SB}) and Eq.~(\ref{NB}), respectively. The temperature and chiral chemical potential dependence of the Seebeck coefficient is shown in the left panel of Fig.~\ref{f3}. The Seebeck coefficient exhibits a pronounced dependence on the chiral chemical potential, particularly in the low-temperature region. As the temperature increases, the sensitivity of the Seebeck coefficient to the chiral chemical potential becomes weaker, consistent with the diminishing relative importance of the chiral contributions at higher temperatures. 
The corresponding temperature and chiral chemical potential dependence of the Nernst coefficient is shown in the right panel of Fig.~\ref{f3}. Unlike the Seebeck coefficient, the Nernst coefficient exhibits a different response to variations in the chiral chemical potential, with its magnitude decreasing as the chiral chemical potential increases over the parameter range considered. This contrasting behaviour reflects the different combinations of transport contributions entering the Seebeck and Nernst coefficients.

Next, we quantify the significance of the anomalous contributions to the Seebeck and Nernst coefficients by comparing the full results with their conventional counterparts. The conventional Seebeck and Nernst coefficients, obtained in the absence of Berry curvature contributions, are denoted as $S_B^{(0)}$ and $N|{\bf B}|^{(0)}$ respectively, and  are given by,  
\begin{align}
    &S_B^{(0)} =\frac{M_1 M_3 +M_2M_4}{M_1^2 +M_2^2}\label{SB1}, \\
    &N|{\bf B}|^{(0)} =\frac{M_1 M_4 -M_3M_2}{M_1^2 +M_2^2}\label{NB1}.
\end{align}
The integrals $M_{(1,2,3,4)}$ appearing above are defined as in Eqs.~(\ref{18})–(\ref{21}), but with $\Omega =0$, for which $G=1$. This corresponds to neglecting the Berry curvature contributions and retaining only the conventional transport contributions. We emphasize that, in the following analysis, we set $\mu_5 =\mu$, in accordance with the specific system considered in this work. A comparison of the Seebeck and Nernst coefficients with and without the anomalous contributions is depicted in Fig.~\ref{f4}. The quantities $L_3$ and $L_4$ encode the anomalous contributions arising from the chiral nature of the medium and account for the modifications to the thermoelectric transport coefficients through the Berry curvature effects. In particular, they incorporate the contributions associated with the anomalous Hall and magnetization currents. These contributions modify the medium response to an applied temperature gradient and, consequently, affect both the Seebeck and Nernst coefficients. While the conventional contributions are described by the integrals $M_1$, $M_2$, $M_3$, and $M_4$, the additional terms $L_3$ and $L_4$ account for the contributions from anomalous Hall and magnetization currents, respectively. Their combined influence determines how chiral imbalance modifies the thermoelectric responses in the presence of an external magnetic field.

We observe that the anomalous contributions have a rather different influence on the Seebeck and Nernst coefficients. While the anomalous corrections to the Seebeck coefficient remain relatively small over the temperature range considered, their influence on the Nernst coefficient becomes particularly pronounced in the low temperature regime. This difference can be understood in terms of the distinct physical mechanisms governing the two responses. The Seebeck coefficient characterizes the thermoelectric response along the direction of an applied temperature gradient, whereas the Nernst coefficient describes the electric response perpendicular to the temperature gradient in the presence of an external magnetic field. Berry curvature modifies the semi-classical dynamics of chiral particles and introduces additional contributions to the electric current through anomalous velocity and magnetization related effects. In particular, the anomalous Hall current, arising from the Berry curvature-induced anomalous velocity, provides an additional transverse contribution that can directly influence the Nernst response. Furthermore, the intrinsic magnetic moment of chiral fermions gives rise to magnetization related contributions, which can also modify the transverse current.  These effects introduce additional contributions to the Nernst response beyond those arising from conventional Lorentz force dynamics. Notably, with increasing temperature, the relative influence of these corrections decreases, and the full Nernst coefficient approaches its conventional counterpart.

Fig.~\ref{f4} also shows the temperature dependence of the magneto-Thomson coefficient $Th_B$ and the transverse Thomson coefficient $Th_N$ for the chiral and non-chiral cases at a fixed chiral chemical potential, $\mu_5=0.1$ GeV. The magneto-Thomson coefficient exhibits only a small difference between the two cases, indicating that the anomalous contributions have a relatively weak influence on this higher-order thermoelectric response over the temperature range considered. In contrast, the transverse Thomson coefficient shows a more noticeable sensitivity to chiral corrections. This behaviour can be understood from its connection to the Nernst response, whose anomalous contributions are particularly significant in the low-temperature regime. Since the transverse Thomson coefficient is governed by the temperature dependence of the Nernst response, the Berry curvature induced modifications to the latter are reflected in the transverse Thomson effect. Consequently, the transverse Thomson coefficient provides a more sensitive probe of chiral contributions than the magneto-Thomson coefficient, especially in the low-temperature regimes.

\section{Summary and Outlook}\label{SectionIV}
In this work, we investigated the influence of chiral asymmetry on the magneto-thermoelectric transport properties of a relativistic plasma within the framework of Berry curvature-modified kinetic theory. By incorporating a finite chiral chemical potential in the presence of an external magnetic field, we have explored the modifications to the linear-order thermoelectric coefficients-the Seebeck and Nernst coefficients- and their implications for higher-order responses, particularly the magneto- and transverse Thomson effects. Our study highlights the role of Berry curvature-induced contributions in determining the thermoelectric properties of a chiral medium.

At linear order, we studied the chiral corrections to the Seebeck and Nernst coefficients. We observed that the influence of chirality on these coefficients depends significantly on temperature and the chiral chemical potential. In particular, the anomalous contributions become more prominent in the low-temperature regime, while their relative importance decreases with increasing temperature. We also observed that the Nernst coefficient exhibits a more pronounced sensitivity to the anomalous corrections than the Seebeck coefficient. This behaviour is associated with the contributions of the Berry curvature-induced anomalous Hall and magnetization currents, which modify the transverse thermoelectric response. These findings highlight the importance of Berry curvature effects in determining the transverse thermoelectric properties of a relativistic chiral plasma. Further, we investigated the higher-order thermoelectric responses through the magneto-Thomson and transverse Thomson coefficients. We observed that the transverse Thomson coefficient displays a more noticeable sensitivity to the chirality of the medium. This behaviour is associated with its connection to the temperature dependence of the Nernst response, which receives significant anomalous contributions, particularly at low temperatures. Consequently, the transverse Thomson effect provides a potentially useful signature of chiral contributions to higher-order thermoelectric transport. 

The study of nonlinear charge and thermal transport in a relativistic plasma with chiral asymmetry, particularly in the presence of spacetime-dependent electromagnetic fields, would be an interesting direction for future research. Exploring the interplay between Berry curvature effects, chiral imbalance, and evolving electromagnetic fields beyond the linear response regime could reveal further transport phenomena. Another important extension would be to employ more realistic collision kernels beyond RTA to examine their influence on chiral transport coefficients. We intend to pursue these directions in future.

\section*{Acknowledgments}
M.K. acknowledges the Department of Science and Technology (DST), Govt. of India, for the INSPIRE-Faculty award (DST/INSPIRE/04/2024/001794), and the Faculty Research Scheme (FRS project number: MISC 0240) at IIT (ISM) Dhanbad.

\bibliography{ref}

@article{Kharzeev:2013ffa,
    author = "Kharzeev, Dmitri E.",
    title = "{The Chiral Magnetic Effect and Anomaly-Induced Transport}",
    eprint = "1312.3348",
    archivePrefix = "arXiv",
    primaryClass = "hep-ph",
    doi = "10.1016/j.ppnp.2014.01.002",
    journal = "Prog. Part. Nucl. Phys.",
    volume = "75",
    pages = "133--151",
    year = "2014"
}

@article{Hidaka:2017auj,
    author = "Hidaka, Yoshimasa and Pu, Shi and Yang, Di-Lun",
    title = "{Nonlinear Responses of Chiral Fluids from Kinetic Theory}",
    eprint = "1710.00278",
    archivePrefix = "arXiv",
    primaryClass = "hep-th",
    reportNumber = "RIKEN-QHP-260, RIKEN-iTHEMS-Report-17",
    doi = "10.1103/PhysRevD.97.016004",
    journal = "Phys. Rev. D",
    volume = "97",
    number = "1",
    pages = "016004",
    year = "2018"
}

@article{Shovkovy:2021yyw,
    author = "Shovkovy, Igor A.",
    title = "{Anomalous plasma: chiral magnetic effect and all that}",
    eprint = "2111.11416",
    archivePrefix = "arXiv",
    primaryClass = "nucl-th",
    doi = "",
    month = "11",
    year = "2021"
}

@article{Fukushima:2008xe,
    author = "Fukushima, Kenji and Kharzeev, Dmitri E. and Warringa, Harmen J.",
    title = "{The Chiral Magnetic Effect}",
    eprint = "0808.3382",
    archivePrefix = "arXiv",
    primaryClass = "hep-ph",
    doi = "10.1103/PhysRevD.78.074033",
    journal = "Phys. Rev. D",
    volume = "78",
    pages = "074033",
    year = "2008"
}

@article{Kharzeev:2024zzm,
    author = "Kharzeev, Dmitri E. and Liao, Jinfeng and Tribedy, Prithwish",
    title = "{Chiral magnetic effect in heavy ion collisions: The present and future}",
    eprint = "2405.05427",
    archivePrefix = "arXiv",
    primaryClass = "nucl-th",
    doi = "10.1142/9789811294679_0006",
    journal = "Int. J. Mod. Phys. E",
    volume = "33",
    number = "09",
    pages = "2430007",
    year = "2024"
}

@article{Kharzeev:2007jp,
    author = "Kharzeev, Dmitri E. and McLerran, Larry D. and Warringa, Harmen J.",
    title = "{The Effects of topological charge change in heavy ion collisions: 'Event by event P and CP violation'}",
    eprint = "0711.0950",
    archivePrefix = "arXiv",
    primaryClass = "hep-ph",
    doi = "10.1016/j.nuclphysa.2008.02.298",
    journal = "Nucl. Phys. A",
    volume = "803",
    pages = "227--253",
    year = "2008"
}

@article{ALICE:2019sgg,
    author = "Acharya, Shreyasi and others",
    collaboration = "ALICE",
    title = "{Probing the effects of strong electromagnetic fields with charge-dependent directed flow in Pb-Pb collisions at the LHC}",
    eprint = "1910.14406",
    archivePrefix = "arXiv",
    primaryClass = "nucl-ex",
    reportNumber = "CERN-EP-2019-241",
    doi = "10.1103/PhysRevLett.125.022301",
    journal = "Phys. Rev. Lett.",
    volume = "125",
    number = "2",
    pages = "022301",
    year = "2020"
}

@article{Deng:2012pc,
    author = "Deng, Wei-Tian and Huang, Xu-Guang",
    title = "{Event-by-event generation of electromagnetic fields in heavy-ion collisions}",
    eprint = "1201.5108",
    archivePrefix = "arXiv",
    primaryClass = "nucl-th",
    doi = "10.1103/PhysRevC.85.044907",
    journal = "Phys. Rev. C",
    volume = "85",
    pages = "044907",
    year = "2012"
}

@article{Joyce:1997uy,
    author = "Joyce, M. and Shaposhnikov, Mikhail E.",
    title = "{Primordial magnetic fields, right-handed electrons, and the Abelian anomaly}",
    eprint = "astro-ph/9703005",
    archivePrefix = "arXiv",
    reportNumber = "CERN-TH-97-31",
    doi = "10.1103/PhysRevLett.79.1193",
    journal = "Phys. Rev. Lett.",
    volume = "79",
    pages = "1193--1196",
    year = "1997"
}

@article{Ohnishi:2014uea,
    author = "Ohnishi, Akira and Yamamoto, Naoki",
    title = "{Magnetars and the Chiral Plasma Instabilities}",
    eprint = "1402.4760",
    archivePrefix = "arXiv",
    primaryClass = "astro-ph.HE",
    reportNumber = "YITP-14-14",
    month = "2",
    year = "2014"
}

@article{Charbonneau:2009ax,
    author = "Charbonneau, James and Zhitnitsky, Ariel",
    title = "{Topological Currents in Neutron Stars: Kicks, Precession, Toroidal Fields, and Magnetic Helicity}",
    eprint = "0903.4450",
    archivePrefix = "arXiv",
    primaryClass = "astro-ph.HE",
    doi = "10.1088/1475-7516/2010/08/010",
    journal = "JCAP",
    volume = "08",
    pages = "010",
    year = "2010"
}

@article{Chen:2016xtg,
    author = "Chen, Jiunn-Wei and Ishii, Takeaki and Pu, Shi and Yamamoto, Naoki",
    title = "{Nonlinear Chiral Transport Phenomena}",
    eprint = "1603.03620",
    archivePrefix = "arXiv",
    primaryClass = "hep-th",
    reportNumber = "MIT-CTP-4778",
    doi = "10.1103/PhysRevD.93.125023",
    journal = "Phys. Rev. D",
    volume = "93",
    number = "12",
    pages = "125023",
    year = "2016"
}

@article{She:2017icp,
    author = "She, Duan and Feng, Sheng-Qin and Zhong, Yang and Yin, Zhong-Bao",
    title = "{Chiral magnetic currents with QGP medium response in heavy ion collisions at RHIC and LHC energies}",
    eprint = "1709.04662",
    archivePrefix = "arXiv",
    primaryClass = "hep-ph",
    doi = "10.1140/epja/i2018-12481-x",
    journal = "Eur. Phys. J. A",
    volume = "54",
    number = "3",
    pages = "48",
    year = "2018"
}

@article{Son:2009tf,
    author = "Son, Dam T. and Surowka, Piotr",
    title = "{Hydrodynamics with Triangle Anomalies}",
    eprint = "0906.5044",
    archivePrefix = "arXiv",
    primaryClass = "hep-th",
    reportNumber = "INT-PUB-09-030",
    doi = "10.1103/PhysRevLett.103.191601",
    journal = "Phys. Rev. Lett.",
    volume = "103",
    pages = "191601",
    year = "2009"
}

@article{Hattori:2017usa,
    author = "Hattori, Koichi and Hirono, Yuji and Yee, Ho-Ung and Yin, Yi",
    title = "{MagnetoHydrodynamics with chiral anomaly: phases of collective excitations and instabilities}",
    eprint = "1711.08450",
    archivePrefix = "arXiv",
    primaryClass = "hep-th",
    reportNumber = "MIT-CTP/4958, MIT-CTP-4958",
    doi = "10.1103/PhysRevD.100.065023",
    journal = "Phys. Rev. D",
    volume = "100",
    number = "6",
    pages = "065023",
    year = "2019"
}

@article{Das:2020beh,
    author = "Das, Arpan and Mishra, Hiranmaya and Mohapatra, Ranjita K.",
    title = "{Magneto-Seebeck coefficient and Nernst coefficient of a hot and dense hadron gas}",
    eprint = "2004.04665",
    archivePrefix = "arXiv",
    primaryClass = "hep-ph",
    doi = "10.1103/PhysRevD.102.014030",
    journal = "Phys. Rev. D",
    volume = "102",
    number = "1",
    pages = "014030",
    year = "2020"
}

@article{Kurian:2021zyb,
    author = "Kurian, Manu",
    title = "{Thermoelectric behavior of hot collisional and magnetized QCD medium from an effective kinetic theory}",
    eprint = "2102.00435",
    archivePrefix = "arXiv",
    primaryClass = "hep-ph",
    reportNumber = "Physical Review D (Vol. 103, No. 5)",
    doi = "10.1103/PhysRevD.103.054024",
    journal = "Phys. Rev. D",
    volume = "103",
    number = "5",
    pages = "054024",
    year = "2021"
}

@article{Khan:2023kkg,
    author = "Khan, Salman Ahamad and Dey, Debarshi and Patra, Binoy krishna",
    title = "{Thermoelectric response of a hot and weakly magnetized anisotropic QCD medium}",
    eprint = "2309.08467",
    archivePrefix = "arXiv",
    primaryClass = "hep-ph",
    doi = "10.1103/PhysRevC.110.015201",
    journal = "Phys. Rev. C",
    volume = "110",
    number = "1",
    pages = "015201",
    year = "2024"
}

@article{Zhang:2024htn,
    author = "Zhang, He-Xia and Shen, Ke-Ming and Xiao, Yu-Xin and Zhang, Ben-Wei",
    title = "{Impact of the magnetothermoelectric effect on the diffusion of conserved charges in hot and dense hadronic matter}",
    eprint = "2403.02705",
    archivePrefix = "arXiv",
    primaryClass = "nucl-th",
    doi = "10.1103/PhysRevD.110.034023",
    journal = "Phys. Rev. D",
    volume = "110",
    number = "3",
    pages = "034023",
    year = "2024"
}

@article{Nandy_2021,
    author = "Nandy, Snehasish and Zeng, Chuanchang and Tewari, Sumanta",
    title = "{Chiral anomaly induced nonlinear Hall effect in semimetals with multiple Weyl points}",
    eprint = "2104.14969",
    archivePrefix = "arXiv",
    primaryClass = "cond-mat.mes-hall",
    doi = "10.1103/physrevb.104.205124",
    journal = "Phys. Rev. B",
    volume = "104",
    number = "20",
    pages = "205124",
    year = "2021"
}

@article{Karmakar:2019tdp,
    author = "Karmakar, Bithika and Ghosh, Ritesh and Bandyopadhyay, Aritra and Haque, Najmul and Mustafa, Munshi G.",
    title = "{Anisotropic pressure of deconfined QCD matter in presence of strong magnetic field within one-loop approximation}",
    eprint = "1902.02607",
    archivePrefix = "arXiv",
    primaryClass = "hep-ph",
    doi = "10.1103/PhysRevD.99.094002",
    journal = "Phys. Rev. D",
    volume = "99",
    number = "9",
    pages = "094002",
    year = "2019"
}

@article{Kurian:2017yxj,
    author = "Kurian, Manu and Chandra, Vinod",
    title = "{Effective description of hot QCD medium in strong magnetic field and longitudinal conductivity}",
    eprint = "1709.08320",
    archivePrefix = "arXiv",
    primaryClass = "nucl-th",
    doi = "10.1103/PhysRevD.96.114026",
    journal = "Phys. Rev. D",
    volume = "96",
    number = "11",
    pages = "114026",
    year = "2017"
}

@article{takahagi2025observation,
  title={Observation of the transverse Thomson effect},
  author={Takahagi, Atsushi and Hirai, Takamasa and Alasli, Abdulkareem and Park, Sang J and Nagano, Hosei and Uchida, Ken-ichi},
  eprint = {2501.05857},
archivePrefix = {arXiv},
primaryClass = {cond-mat.mtrl-sci},
doi = {10.1038/s41567-025-02936-3},
  journal={Nature Physics},
  volume={21},
  number={8},
  pages={1283--1289},
  year={2025},
  publisher={Nature Publishing Group UK, London}
}

@article{Singh:2025oja,
    author = "Singh, Kamaljeet and Pradhan, Kshitish Kumar and Sahoo, Raghunath",
    title = "{Magneto-Thomson and transverse Thomson effects in an interacting hadron gas in the presence of an external magnetic field}",
    eprint = "2506.22086",
    archivePrefix = "arXiv",
    primaryClass = "hep-ph",
    doi = "10.1103/crwt-166d",
    journal = "Phys. Rev. D",
    volume = "113",
    number = "3",
    pages = "034021",
    year = "2026"
}

@article{Singh:2025rwc,
    author = "Singh, Kamaljeet and Pradhan, Kshitish Kumar and Sahu, Dushmanta and Sahoo, Raghunath",
    title = "{Thermoelectric effects of an interacting hadron gas in the presence of an external magnetic field}",
    eprint = "2502.16853",
    archivePrefix = "arXiv",
    primaryClass = "hep-ph",
    doi = "10.1103/PhysRevD.111.074033",
    journal = "Phys. Rev. D",
    volume = "111",
    number = "7",
    pages = "074033",
    year = "2025"
}

@article{Ghosh:2023ghi,
    author = "Ghosh, Ritesh and Jamal, Mohammad Yousuf and Kurian, Manu",
    title = "{Impact of the chiral asymmetry and a magnetic field on the passage of an energetic test parton in a QCD medium}",
    eprint = "2306.10247",
    archivePrefix = "arXiv",
    primaryClass = "hep-ph",
    doi = "10.1103/PhysRevD.108.054035",
    journal = "Phys. Rev. D",
    volume = "108",
    number = "5",
    pages = "054035",
    year = "2023"
}

@article{Singh:2025geq,
    author = "Singh, Kamaljeet and Sahoo, Raghunath",
    title = "{Thermoelectric Thomson coefficient of quark-gluon plasma in the presence of a time-varying magnetic field}",
    eprint = "2504.21734",
    archivePrefix = "arXiv",
    primaryClass = "hep-ph",
    doi = "10.1103/lsx5-43qg",
    journal = "Phys. Rev. D",
    volume = "112",
    number = "3",
    pages = "034032",
    year = "2025"
}

@article{Jamal:2026rjk,
    author = "Jamal, Mohammad Yousuf",
    title = "{Parton wakes and field angular momentum in chiral QCD plasma}",
    eprint = "2606.15739",
    archivePrefix = "arXiv",
    primaryClass = "hep-ph",
    doi = "10.1103/dhc8-r85y",
    journal = "Phys. Rev. D",
    volume = "114",
    number = "9",
    pages = "L091502",
    year = "2026"
}

@article{Shaikh:2024tjn,
    author = "Shaikh, Anowar and Rath, Shubhalaxmi and Dash, Sadhana and Panda, Binata",
    title = "{Investigating the Seebeck effect of the QGP medium using a novel relaxation time approximation model}",
    eprint = "2411.04244",
    archivePrefix = "arXiv",
    primaryClass = "hep-ph",
    doi = "10.1103/PhysRevD.111.096011",
    journal = "Phys. Rev. D",
    volume = "111",
    number = "9",
    pages = "096011",
    year = "2025"
}

@article{K:2022pzc,
    author = "K, Gowthama K. and Kurian, Manu and Chandra, Vinod",
    title = "{Thermal and thermoelectric responses of hot QCD medium in time-varying magnetic fields}",
    eprint = "2205.14427",
    archivePrefix = "arXiv",
    primaryClass = "hep-ph",
    doi = "10.1103/PhysRevD.106.034008",
    journal = "Phys. Rev. D",
    volume = "106",
    number = "3",
    pages = "034008",
    year = "2022"
}

@article{Panday:2021itx,
    author = "Panday, Pushpa and Patra, Binoy Krishna",
    title = "{Chirality dependence in charge and heat transport in thermal QCD}",
    eprint = "2112.12950",
    archivePrefix = "arXiv",
    primaryClass = "nucl-th",
    doi = "10.1103/PhysRevD.105.116009",
    journal = "Phys. Rev. D",
    volume = "105",
    number = "11",
    pages = "116009",
    year = "2022"
}

@article{Hattori:2022hyo,
    author = "Hattori, Koichi and Hongo, Masaru and Huang, Xu-Guang",
    title = "{New Developments in Relativistic Magnetohydrodynamics}",
    eprint = "2207.12794",
    archivePrefix = "arXiv",
    primaryClass = "hep-th",
    reportNumber = "RIKEN-iTHEMS-Report-22",
    doi = "10.3390/sym14091851",
    journal = "Symmetry",
    volume = "14",
    number = "9",
    pages = "1851",
    year = "2022"
}

@article{Goswami:2023eol,
    author = "Goswami, Kangkan and Sahu, Dushmanta and Dey, Jayanta and Sahoo, Raghunath and Stock, Reinhard",
    title = "{Anisotropy of magnetized quark matter}",
    eprint = "2310.02711",
    archivePrefix = "arXiv",
    primaryClass = "hep-ph",
    doi = "10.1103/PhysRevD.109.074012",
    journal = "Phys. Rev. D",
    volume = "109",
    number = "7",
    pages = "074012",
    year = "2024"
}

@article{Shi:2019wzi,
    author = "Shi, Shuzhe and Zhang, Hui and Hou, Defu and Liao, Jinfeng",
    title = "{Signatures of Chiral Magnetic Effect in the Collisions of Isobars}",
    eprint = "1910.14010",
    archivePrefix = "arXiv",
    primaryClass = "nucl-th",
    doi = "10.1103/PhysRevLett.125.242301",
    journal = "Phys. Rev. Lett.",
    volume = "125",
    pages = "242301",
    year = "2020"
}

@article{Hattori:2016emy,
    author = "Hattori, Koichi and Huang, Xu-Guang",
    title = "{Novel quantum phenomena induced by strong magnetic fields in heavy-ion collisions}",
    eprint = "1609.00747",
    archivePrefix = "arXiv",
    primaryClass = "nucl-th",
    reportNumber = "RBRC-1202",
    doi = "10.1007/s41365-016-0178-3",
    journal = "Nucl. Sci. Tech.",
    volume = "28",
    number = "2",
    pages = "26",
    year = "2017"
}

@article{Kharzeev:2015znc,
    author = "Kharzeev, D. E. and Liao, J. and Voloshin, S. A. and Wang, G.",
    title = "{Chiral magnetic and vortical effects in high-energy nuclear collisions{\textemdash}A status report}",
    eprint = "1511.04050",
    archivePrefix = "arXiv",
    primaryClass = "hep-ph",
    doi = "10.1016/j.ppnp.2016.01.001",
    journal = "Prog. Part. Nucl. Phys.",
    volume = "88",
    pages = "1--28",
    year = "2016"
}

@article{Stephanov:2012ki,
    author = "Stephanov, M. A. and Yin, Y.",
    title = "{Chiral Kinetic Theory}",
    eprint = "1207.0747",
    archivePrefix = "arXiv",
    primaryClass = "hep-th",
    doi = "10.1103/PhysRevLett.109.162001",
    journal = "Phys. Rev. Lett.",
    volume = "109",
    pages = "162001",
    year = "2012"
}

@article{Son:2012wh,
    author = "Son, Dam Thanh and Yamamoto, Naoki",
    title = "{Berry Curvature, Triangle Anomalies, and the Chiral Magnetic Effect in Fermi Liquids}",
    eprint = "1203.2697",
    archivePrefix = "arXiv",
    primaryClass = "cond-mat.mes-hall",
    reportNumber = "INT-PUB-11-010",
    doi = "10.1103/PhysRevLett.109.181602",
    journal = "Phys. Rev. Lett.",
    volume = "109",
    pages = "181602",
    year = "2012"
}

@article{Son:2012zy,
    author = "Son, Dam Thanh and Yamamoto, Naoki",
    title = "{Kinetic theory with Berry curvature from quantum field theories}",
    eprint = "1210.8158",
    archivePrefix = "arXiv",
    primaryClass = "hep-th",
    reportNumber = "EFI-12-29, INT-PUB-12-051, YITP-12-86, YITP-12-95",
    doi = "10.1103/PhysRevD.87.085016",
    journal = "Phys. Rev. D",
    volume = "87",
    number = "8",
    pages = "085016",
    year = "2013"
}

@article{Hidaka:2016yjf,
    author = "Hidaka, Yoshimasa and Pu, Shi and Yang, Di-Lun",
    title = "{Relativistic Chiral Kinetic Theory from Quantum Field Theories}",
    eprint = "1612.04630",
    archivePrefix = "arXiv",
    primaryClass = "hep-th",
    doi = "10.1103/PhysRevD.95.091901",
    journal = "Phys. Rev. D",
    volume = "95",
    number = "9",
    pages = "091901",
    year = "2017"
}

@article{Manuel:2014dza,
    author = "Manuel, Cristina and Torres-Rincon, Juan M.",
    title = "{Chiral transport equation from the quantum Dirac Hamiltonian and the on-shell effective field theory}",
    eprint = "1404.6409",
    archivePrefix = "arXiv",
    primaryClass = "hep-ph",
    doi = "10.1103/PhysRevD.90.076007",
    journal = "Phys. Rev. D",
    volume = "90",
    number = "7",
    pages = "076007",
    year = "2014"
}

@article{Satow:2014lva,
    author = "Satow, Daisuke and Yee, Ho-Ung",
    title = "{Chiral Magnetic Effect at Weak Coupling with Relaxation Dynamics}",
    eprint = "1406.1150",
    archivePrefix = "arXiv",
    primaryClass = "hep-ph",
    reportNumber = "BNL-105312-2014-JA, RBRC-1076, RIKEN-QHP-112",
    doi = "10.1103/PhysRevD.90.014027",
    journal = "Phys. Rev. D",
    volume = "90",
    number = "1",
    pages = "014027",
    year = "2014"
}

@article{K:2021sct,
    author = "K, Gowthama K. and Kurian, Manu and Chandra, Vinod",
    title = "{Electromagnetic response of hot QCD medium in the presence of background time-varying fields}",
    eprint = "2108.06791",
    archivePrefix = "arXiv",
    primaryClass = "hep-ph",
    doi = "10.1103/PhysRevD.104.094037",
    journal = "Phys. Rev. D",
    volume = "104",
    number = "9",
    pages = "094037",
    year = "2021"
}

@article{Kurian:2018qwb,
    author = "Kurian, Manu and Mitra, Sukanya and Ghosh, Snigdha and Chandra, Vinod",
    title = "{Transport coefficients of hot magnetized QCD matter beyond the lowest Landau level approximation}",
    eprint = "1805.07313",
    archivePrefix = "arXiv",
    primaryClass = "nucl-th",
    doi = "10.1140/epjc/s10052-019-6649-z",
    journal = "Eur. Phys. J. C",
    volume = "79",
    number = "2",
    pages = "134",
    year = "2019"
}

@article{Gorbar:2016qfh,
    author = "Gorbar, E. V. and Shovkovy, I. A. and Vilchinskii, S. and Rudenok, I. and Boyarsky, A. and Ruchayskiy, O.",
    title = "{Anomalous Maxwell equations for inhomogeneous chiral plasma}",
    eprint = "1603.03442",
    archivePrefix = "arXiv",
    primaryClass = "hep-th",
    doi = "10.1103/PhysRevD.93.105028",
    journal = "Phys. Rev. D",
    volume = "93",
    number = "10",
    pages = "105028",
    year = "2016"
}

@article{Dayi:2017xrr,
    author = {Dayi, {\"O}mer F. and Kilin{\c{c}}arslan, Eda},
    title = "{Nonlinear Chiral Plasma Transport in Rotating Coordinates}",
    eprint = "1705.01267",
    archivePrefix = "arXiv",
    primaryClass = "hep-th",
    doi = "10.1103/PhysRevD.96.043514",
    journal = "Phys. Rev. D",
    volume = "96",
    number = "4",
    pages = "043514",
    year = "2017"
}

@article{Sarkar:2026dtg,
    author = "Sarkar, Arnab and Kurian, Manu",
    title = "{Particle diffusion in magnetized QCD matter with a realistic equation of state}",
    eprint = "2611.16656",
    archivePrefix = "arXiv",
    primaryClass = "hep-ph",
    month = "11",
    year = "2026"
}

@article{Gorbar:2016sey,
    author = "Gorbar, E. V. and Miransky, V. A. and Shovkovy, I. A. and Sukhachov, P. O.",
    title = "{Chiral magnetic plasmons in anomalous relativistic matter}",
    eprint = "1611.05470",
    archivePrefix = "arXiv",
    primaryClass = "cond-mat.mes-hall",
    doi = "10.1103/PhysRevB.95.115202",
    journal = "Phys. Rev. B",
    volume = "95",
    number = "11",
    pages = "115202",
    year = "2017"
}

@article{Chen:2014cla,
    author = "Chen, Jing-Yuan and Son, Dam T. and Stephanov, Mikhail A. and Yee, Ho-Ung and Yin, Yi",
    title = "{Lorentz Invariance in Chiral Kinetic Theory}",
    eprint = "1404.5963",
    archivePrefix = "arXiv",
    primaryClass = "hep-th",
    reportNumber = "EFI-14-7, RBRC-1068",
    doi = "10.1103/PhysRevLett.113.182302",
    journal = "Phys. Rev. Lett.",
    volume = "113",
    number = "18",
    pages = "182302",
    year = "2014"
}

@article{Das:2019ppb,
    author = "Das, Arpan and Mishra, Hiranmaya and Mohapatra, Ranjita K.",
    title = "{Electrical conductivity and Hall conductivity of a hot and dense quark gluon plasma in a magnetic field: A quasiparticle approach}",
    eprint = "1907.05298",
    archivePrefix = "arXiv",
    primaryClass = "hep-ph",
    doi = "10.1103/PhysRevD.101.034027",
    journal = "Phys. Rev. D",
    volume = "101",
    number = "3",
    pages = "034027",
    year = "2020"
}

@article{Das:2019pqd,
    author = "Das, Arpan and Mishra, Hiranmaya and Mohapatra, Ranjita K.",
    title = "{Transport coefficients of hot and dense hadron gas in a magnetic field: a relaxation time approach}",
    eprint = "1909.06202",
    archivePrefix = "arXiv",
    primaryClass = "hep-ph",
    doi = "10.1103/PhysRevD.100.114004",
    journal = "Phys. Rev. D",
    volume = "100",
    number = "11",
    pages = "114004",
    year = "2019"
}

@article{Anderson:1974nyl,
    author = "Anderson, J. L. and Witting, H. R.",
    title = "{A relativistic relaxation-time model for the Boltzmann equation}",
    doi = "10.1016/0031-8914(74)90355-3",
    journal = "Physica",
    volume = "74",
    number = "3",
    pages = "466--488",
    year = "1974"
}

@article{Sadofyev:2010is,
    author = "Sadofyev, A. V. and Shevchenko, V. I. and Zakharov, V. I.",
    title = "{Notes on chiral hydrodynamics within effective theory approach}",
    eprint = "1012.1958",
    archivePrefix = "arXiv",
    primaryClass = "hep-th",
    doi = "10.1103/PhysRevD.83.105025",
    journal = "Phys. Rev. D",
    volume = "83",
    pages = "105025",
    year = "2011"
}

@article{Dey:2020sbm,
    author = "Dey, Debarshi and Patra, Binoy Krishna",
    title = "{Seebeck effect in a thermal QCD medium in the presence of strong magnetic field}",
    eprint = "2004.03149",
    archivePrefix = "arXiv",
    primaryClass = "nucl-th",
    doi = "10.1103/PhysRevD.102.096011",
    journal = "Phys. Rev. D",
    volume = "102",
    number = "9",
    pages = "096011",
    year = "2020"
}

@article{Wani:2026yeo,
    author = "Wani, Lateef Ahmad and Khan, Salman Ahamad",
    title = "{Thermo-electric transport in non-extensive QCD matter in presence of magnetic field}",
    eprint = "2607.12589",
    archivePrefix = "arXiv",
    primaryClass = "hep-ph",
    month = "7",
    year = "2026"
}

@article{Gabuzyan:2025ben,
    author = "Gabuzyan, Harutyun and Harutyunyan, Arus and Sedrakian, Armen",
    title = "{Thermoelectric coefficients of two-flavor quark matter from the Kubo formalism}",
    eprint = "2512.02602",
    archivePrefix = "arXiv",
    primaryClass = "nucl-th",
    doi = "10.1103/cqsf-537l",
    journal = "Phys. Rev. D",
    volume = "113",
    number = "3",
    pages = "034023",
    year = "2026"
}

@article{Rath:2025zhw,
    author = "Rath, Shubhalaxmi and Neill, Nicol{\'a}s A.",
    title = "{Studying the thermoelectric properties of an anisotropic QGP medium}",
    eprint = "2511.03054",
    archivePrefix = "arXiv",
    primaryClass = "hep-ph",
    doi = "10.1103/rjkc-9gdc",
    journal = "Phys. Rev. D",
    volume = "113",
    number = "7",
    pages = "076004",
    year = "2026"
}

@article{Panday:2022sxb,
    author = "Panday, Pushpa and Patra, Binoy Krishna",
    title = "{Momentum transport of chiral modes in a thermal QCD medium}",
    eprint = "2211.12303",
    archivePrefix = "arXiv",
    primaryClass = "nucl-th",
    doi = "10.1142/S0218301324500101",
    journal = "Int. J. Mod. Phys. E",
    volume = "33",
    number = "03n04",
    pages = "2450010",
    year = "2024"
}

@article{Khan:2022apd,
    author = "Khan, Salman Ahamad and Patra, Binoy Krishna",
    title = "{Seebeck and Nernst coefficients of a magnetized hot QCD medium with a number conserving kernel}",
    eprint = "2211.10779",
    archivePrefix = "arXiv",
    primaryClass = "hep-ph",
    doi = "10.1103/PhysRevD.107.074034",
    journal = "Phys. Rev. D",
    volume = "107",
    number = "7",
    pages = "074034",
    year = "2023"
}

\end{document}